# Analysis of General Relativistic Effects in the SCOPE Mission

Chao Shen[1,2,*], Jun Lin[3,4,5], Muhammad Zahid [1,6]

[1] School of Science, Harbin Institute of Technology, Shenzhen, 518055, China

[2] National Key Laboratory of Space Environment and Matter Behaviors，Harbin Institute of Technology, Harbin, China

[3] Yunnan Observatories, Chinese Academy of Sciences, Kunming, 650216, China

[4]University of Chinese Academy of Sciences, Beijing 100049, People’s Republic of China

[5]Yunnan Key Laboratory of Solar Physics and Space Science, Kunming 650216, People’s Republic of China

[6] Department of Physics, Shanghai University, Shanghai, 200444, China

*Contact author: shenchao@hit.edu.cn

Abstracts

The continued advancement of spaceflight technology has rendered high-precision spacetime metrology a critical requirement across deep-space exploration, precise orbit determination, and the establishment of temporal-spatial reference frames. The Solar Close Observations and Proximity Experiments (SCOPE), deployed in a highly elliptical inclined orbit with a perihelion of merely 4.95 solar radii, experiences extreme gravitational acceleration up to 30 g and reaches velocities as high as 271 km/s, conditions that collectively establish an exceptional testbed for examining general relativity. This study presents a systematic assessment of the relativistic effects anticipated during the SCOPE mission. Our analysis reveals that the gravitational redshift is significant; by constructing a complete frequency-shift model that incorporates both the gravitational potential and the spacecraft's velocity, it becomes feasible to retrieve, with high fidelity, the convective motions, turbulent dynamics, and temperature profiles of the solar surface. For the two-way microwave link, the solar gravitational field induces a Shapiro time delay of approximately 149 μs, which substantially exceeds typical observational errors and thus necessitates explicit correction during orbit determination and ranging data processing. In the strong-field regime, the geodetic precession reaches about 0.88 arcseconds per day, while the Lense–Thirring effect exhibits promising potential for cumulative measurement over the mission lifetime. Functioning effectively as a "mobile relativistic laboratory,"

SCOPE is expected not only to advance the frontiers of solar physics but also to provide valuable constraints for stringent tests of gravitational theories and to offer practical insights for future deep-space navigation, high-precision timing, and orbital forecasting.

# 1.Introduction

Ever since Einstein put forward general relativity in 1915 (Einstein 1915), the solar system has served as the natural laboratory for testing this theory of gravitation. In contrast to Newton's law of universal gravitation, general relativity predicts a series of subtle corrective effects, including gravitational redshift, gravitational time delay, planetary orbital precession, and frame-dragging (Will 2014). Within this theoretical framework, gravity is described as the curvature of spacetime geometry. In a weak-field, low-velocity environment such as that of the solar system, this curvature-induced effect is extremely small; nevertheless, its cumulative magnitude over time is sufficiently large to be detected by precision experiments and instruments. The verification of these effects has not only solidified the status of general relativity but has also become an indispensable physical foundation for engineering endeavors such as deep-space navigation and precision geodesy (Ashby 2003).

Employing his newly established theory of general relativity, Einstein computed an anomalous perihelion advance of 43 arcseconds per century for Mercury, thereby resolving the long-standing discrepancy in the planet's orbital motion and providing a compelling early confirmation of the theory. Subsequent measurements of the perihelion advances of other planets have all been found to agree with the general-relativistic predictions to within 1% accuracy (Shapiro et al. 1971).

In a gravitational field, the rate of proper time is altered. A photon climbing out of a region of lower gravitational potential (stronger field) to a region of higher potential (weaker field) loses energy, which manifests as a decrease in frequency—i.e., a redshift toward longer wavelengths. The Pound–Rebka experiment of 1960 (Pound & Rebka 1960) made the first terrestrial measurement of this effect, utilizing the Mössbauer effect of gamma rays over a 22.5-meter height difference in a tower at Harvard University; the result agreed with the theoretical prediction to within 10%. The Global Positioning System (GPS), in everyday operation, must continuously correct for the relative frequency offset of approximately $4.5 \times 10^{-10}$ between the satellite clocks (at a weaker potential) and ground receivers (at a stronger potential); failure to apply such corrections would result in a cumulative positional error of roughly 11 km per day. This constitutes the most routine application and verification of general relativity in daily life (Tan et al. 2018).

Starlight grazing the solar limb undergoes a deflection of about 1.75 arcseconds. The 1919 solar eclipse expedition led by Eddington famously brought this prediction to worldwide attention, whereas modern very-long-baseline interferometry (VLBI) has now pushed the measurement precision to the order of 0.01% (Dyson et al. 1920).

When electromagnetic waves traverse a gravitational field, their propagation paths are curved, resulting in a longer travel time than would be expected in flat spacetime. I. I. Shapiro first predicted this effect in 1964 (Shapiro 1964). Radar signals bounced off inner solar-system planets (e.g., Mercury and Venus) acquire an additional time delay when they pass close to the Sun. During the 1970s and 1980s, radar ranging to the Viking landers on Mars yielded round-trip delay measurements consistent with general-relativistic predictions to within 0.1%. More recent two-way microwave link experiments with the Cassini spacecraft in orbit around Saturn, conducted during solar conjunction, have improved the verification accuracy to the $10^{-5}$ level, representing the most precise test of this effect to date (Bertotti et al. 2003).

A gyroscope in orbit, owing to its motion through curved spacetime, experiences two distinct types of relativistic precession: geodetic precession and dragging precession. The former arises from the static curvature of spacetime and manifests as the precession of the orbital angular momentum direction; the latter is caused by the dragging of the surrounding spacetime by the angular momentum of a rotating massive body. Geodetic precession of Earth's rotation axis in the solar gravity—"geodetic precession"—amounts to 1.92 arcsec per century (Fukushima 1991). The Gravity Probe B (GP-B) mission (2004–2011) carried four ultra-precise gyroscopes specifically designed to directly measure both effects in the gravity of Earth (Everitt et al. 2011). The GP-B results yielded a geodetic precession rate of −6601.8 ± 18.3 marcsec/yr (or −6.6018 ± 0.0183 arcsec/yr) and a dragging (Lense–Thirring) precession rate of −37.2 ± 7.2 marcsec/yr; compared with the theoretical predictions of −6606.1 marcsec/yr and −39.2 marcsec/yr, respectively (Everitt et al. 2011), the geodetic verification reached an accuracy better than 0.3%, whereas the frame-dragging measurement achieved 19% (later refined to 12% through improved data calibration). This marked the first direct detection of the frame-dragging effect.

Long-term observations of the lunar orbit have provided indirect confirmation of the geodetic precession of the Earth–Moon system. Lunar laser ranging experiments have successfully determined the lunar geodetic precession (theoretical value: 19.2 mas/yr) to an accuracy of 0.7 arcseconds (Williams et al. 1996). In parallel, precision laser ranging data from the LAGEOS satellites—particularly through specific orbital combinations of LAGEOS-I and LAGEOS-II—have made possible the verification of the exceedingly faint frame-dragging effect (Ciufolini & Pavlis 2004) predicted by general relativity (Ciufolini et al. 2009). This particular combination effectively cancels out the contribution of Earth's quadrupole moment ($J_2$), thereby isolating the dragging signal. Analyses based on ranging data from LAGEOS and LAGEOS II, assuming the general-relativistic value for the geodetic precession, have verified the dragging precession to an accuracy of 10%–30% (Ciufolini et al. 2009). Subsequently, by incorporating observations from the LARES, LAGEOS, and LAGEOS 2 satellites alongside the latest GRACE-based Earth gravity field model GGM05S, the verification precision of the frame-dragging effect has been further improved to 5% (Ciufolini et al. 2016).

As aerospace and space technologies continue to advance at a rapid pace, ever more precise descriptions and measurements of spacetime have become central requirements in engineering practices such as deep-space exploration, precise orbit determination, and the establishment of spatiotemporal reference frames. In this context, missions capable of reaching extremely close distances to the Sun offer an unprecedented opportunity to test general relativity under the stringent conditions of a strong gravitational field and high velocity. The Solar Close Observations and Proximity Experiments mission (SCOPE) (Lin et al. 2021, 2025) represents a vanguard in this direction. The spacecraft is designed to operate in a highly elliptical inclined orbit, with a perihelion distance of only 4.95 solar radii, aphelion of 123 solar radii, and inclination ~64.9°, aiming to investigate physical processes such as coronal heating, coronal mass ejections, and magnetic-field evolution. As the closest human-made object to the Sun, SCOPE experiences a gravitational acceleration as high as 30 g and reaches orbital velocities up to 271 km/s. This unique orbital environment establishes it as an ideal platform for examining the full range of general-relativistic effects. Near perihelion, the special-relativistic time dilation due to high-speed motion and the general-relativistic gravitational time dilation caused by the intense field are superposed, producing an exceptionally large net effect. The magnitude of this effect lies far beyond everyday experience and must be precisely accounted for in both spacecraft operations control and scientific data reduction. Furthermore, the SCOPE mission will provide a valuable opportunity to verify other curved-spacetime phenomena—such as gravitational redshift and orbital perihelion precession—under more extreme parameter regimes. Thus, SCOPE is expected not only to advance the frontiers of solar physics but also to play a pivotal role in deepening the experimental scrutiny of gravitational theory, potentially offering new, tighter constraints on general relativity in stronger-field and higher-velocity regimes, and perhaps even opening a window toward new physics beyond the standard relativistic framework. The present article provides a detailed exposition of the experimental scheme, the expected measurement precision, and the scientific ramifications of the SCOPE mission with respect to the testing of general-relativistic effects.

## 2. Time-dilation effects on the near-Sun probe

The ratio of the onboard clock reading $d\tau_p$ at the near-Sun probe to the reading $d\tau_E$ of a clock located on the Earth's surface—the latter being subject simultaneously to Earth's orbital revolution about the Sun and its diurnal axial rotation—is expressed as

$$\frac{d\tau_E}{d\tau_P} = \frac{\gamma_E^{-1}}{\gamma_P^{-1}} \cdot \frac{\sqrt{1+\dfrac{2\phi_E}{c^2}}}{\sqrt{1+\dfrac{2\phi_P}{c^2}}} = \frac{\sqrt{1-\dfrac{V_E^2}{c^2}}}{\sqrt{1-\dfrac{V_P^2}{c^2}}} \cdot \frac{\sqrt{1+\dfrac{2\phi_E}{c^2}}}{\sqrt{1+\dfrac{2\phi_P}{c^2}}} \tag{1}$$

where the Lorentz factor is $\gamma_E = \left(1-\dfrac{V_E^2}{c^2}\right)^{-1/2}$ ， $\gamma_P = \left(1-\dfrac{V_P^2}{c^2}\right)^{-1/2}$ ， $\mathbf{V}_E = \mathbf{V}_{cor} + \mathbf{V}_{rot}$ 。 Where $\phi_E$ denotes the gravitational potential at the Earth's surface, $\phi_E = -\dfrac{GM_s}{D} - \dfrac{GM_e}{R_E}$, with D being the Sun–Earth distance (1 AU); and $\phi_P$ denotes the gravitational potential at the near-Sun probe position, $\phi_P = -\dfrac{GM_s}{r_P}$, with planetary contributions omitted.

Since the several ratios under the square root in the above expression are all small quantities, a reasonable approximation yields

$$\frac{d\tau_E}{d\tau_P} \approx 1 - \frac{\phi_P}{c^2} + \frac{\phi_E}{c^2} + \frac{V_P^2}{2c^2} - \frac{V_E^2}{2c^2} \tag{2}$$

For the SCOPE mission, taking the perihelion speed $V_P \approx 271 Km/\sec$, and the heliocentric distance $r_P = 5R_s \approx 3.48 \times 10^9 m$, we obtain

$$\frac{d\tau_E}{d\tau_P} \approx 1 + 4.244 \times 10^{-7} - 1.057 \times 10^{-8} + 4.08 \times 10^{-7} - 5.00 \times 10^{-9} \approx 1 + 8.17 \times 10^{-7} \tag{3}$$

Consequently, the onboard clock on SCOPE runs slower each day by $24 \times 3600 \times 8.17 \times 10^{-7} \approx 0.0706 \sec$, which is considerably large and may affect the operations of the probe and the solar scientific measurements of SCOPE. Obviously, It provides a valuable opportunity to test the time-dilation effects in special relativity and general relativity.

NASA's Parker Solar Probe (PSP) (Fox et al. 2016; Raouafi et al. 2023), launched in 2018, is another spacecraft to fly through the Sun's corona to measure magnetic fields, plasma, and energetic particles. Using seven Venus gravity assists, it achieved a final heliocentric orbit with perihelion ~$6.86 \times 10^{9}$ m (9.86Rs), semi-major axis ~$5.8 \times 10^{10}$ m, aphelion ~$1.1 \times 10^{11}$ m, and inclination ~3.4°. At closest approach, its speed reaches ~192 Km/s, making it the fastest artificial object to date. PSP therefore also undergoes appreciable gravitational and kinematic time dilation. For PSP, with perihelion speed $V_P \approx 192 Km / \sec$ and heliocentric distance $r_P \approx 6.86 \times 10^{9} m$, we have

$$\frac{d\tau_E}{d\tau_P} \approx 1 + 4.52 \times 10^{-7} \tag{4}$$

Thus, the PSP onboard clock accumulates a daily slowdown of $24 \times 3600 \times 4.52 \times 10^{-7} \approx 0.0392 \sec$, which is also very significant.

## 3. Gravitational redshift of spectral lines during solar close-proximity observation

The near-Sun probe travels at high speed along its near-solar orbit. Its atom imaging spectrometer observations can be used to analyze solar-surface convection, co-rotation processes, and global temperature distributions. In this section, we examine the effects of gravitation on spectral detection from the close-approach probe.

Figure 1 presents a schematic illustration, in the heliocentric–celestial reference frame, of the near-Sun probe observing atom spectra from the solar surface.

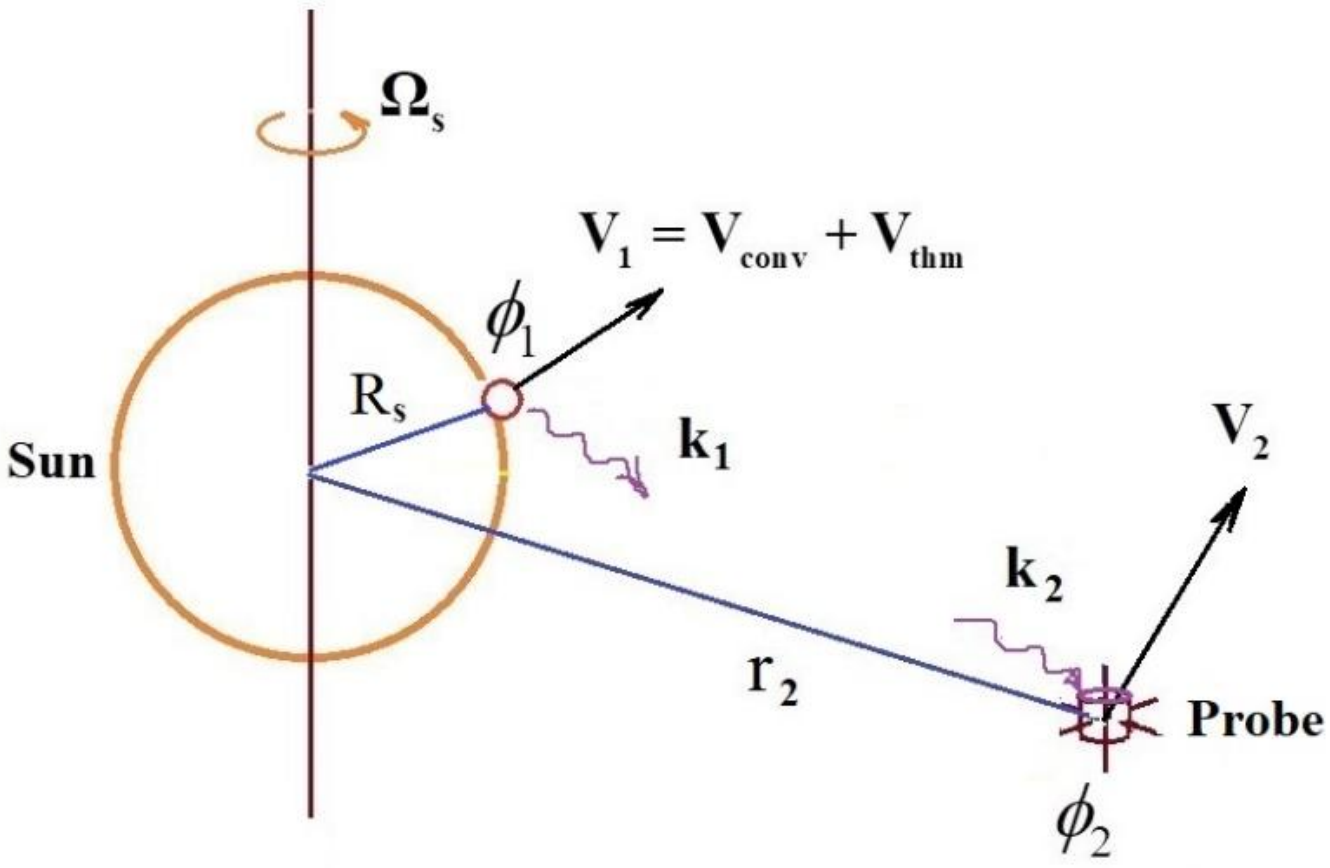

Fig. 1 Schematic diagram of the near-Sun probe observing atom spectra from the solar surface, in the heliocentric–celestial reference frame. The velocity $\mathbf{V}_1$ of an atom on the solar surface is the superposition of the bulk convection velocity $\mathbf{V}_{\mathbf{conv}}$ and the thermal velocity $\mathbf{V}_{\mathbf{thm}}$; its emitted photon wave vector is $\mathbf{k}_1$. The near-Sun probe has velocity $\mathbf{V}_2$, and the measured photon wave vector is $\mathbf{k}_2$. The gravitational potential at the solar surface is $\phi_1$, while that at the probe location is $\phi_2$.

In the Sun–Earth system, the Sun possesses a large mass $M_s$， and the Earth has mass $M_E$. Owing to gravity, spacetime in the solar system is slightly curved, and the metric can be approximated (post-Newtonian weak-field approximation) as

$$ds^2 = -c^2 d\tau^2 = -(1+\frac{2\phi}{c^2})c^2dt^2 + \frac{2A_i}{c}cdtdx^i + (1-\frac{2\phi}{c^2})\left[(dx^1)^2 + (dx^2)^2 + (dx^3)^2\right] \tag{5}$$

where， $\phi$ is the gravitational scalar potential as

$$\phi = -G\int \frac{\rho(\mathbf{x}')}{|\mathbf{x}-\mathbf{x}'|}\mathrm{d}^3\mathbf{x}' \tag{6}$$

Thus the gravitational scalar potential at any point in the solar system can be regarded as the sum of the solar potential and the planetary potentials. $\mathbf{A}$ is the gravitational vector potential arising from the motion of the gravitational sources:

$$\mathbf{A}(\mathbf{x}) = -\frac{4G}{c^2}\int \frac{\rho(\mathbf{x}')\,\mathbf{v}(\mathbf{x}')}{|\mathbf{x}-\mathbf{x}'|}\mathrm{d}^3\mathbf{x}' \tag{7}$$

Since the Sun and planets in the solar system move at low speeds (far below the speed of light), the vector potential $\mathbf{A}$ induces a relatively weak spacetime curvature and can be neglected ($\left|\frac{2\mathbf{A}}{\mathrm{c}}\right| = \left|\frac{2\phi}{c^2}\right|$)

In the heliocentric–celestial reference frame, the ratio of the proper time $d\tau_1$ of a static clock on the solar surface to the proper time $d\tau_2$ of a static clock at the near-Sun probe position is

$$\frac{d\tau_1}{d\tau_2} = \frac{\sqrt{1+\frac{2\phi_1}{c^2}}}{\sqrt{1+\frac{2\phi_2}{c^2}}} \tag{8}$$

Where $\phi_1$ is the gravitational potential at the solar surface, $\phi_1 = -\frac{GM_s}{R_s}$ (planetary contributions omitted); $\phi_2$ is the gravitational potential at the near-Sun probe location, $\phi_2 = -\frac{GM_s}{r_2}$， again, neglecting other planets and the Moon.

From the heliocentric–celestial reference frame, the frequency of a photon emitted by the solar-surface source atom is $\nu_1$, with wave vector $k_1 = \frac{\nu_1}{c}$, and period $T_1 = \nu_1^{-1}$ ; upon propagation to the near-Sun probe, the photon frequency becomes $\nu_2$, wave vector $k_2 = \frac{\nu_2}{c}$, and period $T_2 = \nu_2^{-1}$. Then

$$\frac{\nu_1}{\nu_2} = \frac{T_1}{T_2} = \frac{\sqrt{1+\frac{2\phi_1}{c^2}}}{\sqrt{1+\frac{2\phi_2}{c^2}}} \tag{9}$$

On the solar surface, the source atom is moving; its velocity includes the co-rotation velocity of the solar chromosphere $\mathbf{V_{sr}} = \mathbf{\Omega_s} \times \mathbf{r_s}$, the turbulent velocity of solar-surface plasma $\mathbf{v_f}$， and the thermal velocity of particles $\mathbf{v_{th}}$; Since these velocities are far below $c$, the Galilean velocity superposition rule yields the source atom velocity relative to the heliocentric–celestial frame:

$$\mathbf{V_1} = \mathbf{V_{sr}} + \mathbf{V_f} + \mathbf{V_{th}} \tag{10}$$

In the source rest frame (instantaneous rest frame), the frequency of the emitted photon (subject to the Doppler effect, i.e., the proper frequency $f_0$) is

$$f_1 = \gamma_{v_1} \nu_1 (1 - \frac{\hat{\mathbf{k}}_1 \cdot \mathbf{V}_1}{c}) \tag{11}$$

with Lorentz factor $\gamma_{V_1} = \frac{1}{\sqrt{1 - \frac{V_1^2}{c^2}}}$ and $\hat{\mathbf{k}} = \frac{\mathbf{k}}{k}$.

In the heliocentric–celestial frame, the near-Sun probe velocity is $\mathbf{V_2}$. In the probe's instantaneous rest frame, the frequency of the atom spectral line measured by the payload is

$$f_2 = \gamma_{V_2} \nu_2 (1 - \frac{\hat{\mathbf{k}}_2 \cdot \mathbf{V}_2}{c}) \tag{12}$$

Consequently, the ratio of the observed atom spectral frequency $f_2$ to the source $H_\alpha$ spectral frequency $f_1$ is

$$\frac{f_2}{f_1} = \frac{\gamma_{V_2} \nu_2 (1 - \frac{\hat{\mathbf{k}}_2 \cdot \mathbf{V}_2}{c})}{\gamma_{V_1} \nu_1 (1 - \frac{\hat{\mathbf{k}}_1 \cdot \mathbf{V}_1}{c})} = \frac{\sqrt{1 + \frac{2\phi_1}{c^2}}}{\sqrt{1 + \frac{2\phi_2}{c^2}}} \cdot \frac{\sqrt{1 - \frac{V_1^2}{c^2}}}{\sqrt{1 - \frac{V_2^2}{c^2}}} \cdot \frac{1 - \frac{\hat{\mathbf{k}}_2 \cdot \mathbf{V}_2}{c}}{1 - \frac{\hat{\mathbf{k}}_1 \cdot \mathbf{V}_1}{c}} \tag{13}$$

If the intrinsic wavelength of the atom line is $\lambda_1 = \lambda_0$， and the observed wavelength is $\lambda_2$， then

$$1+z=\frac{\lambda_2}{\lambda_1}=\frac{f_1}{f_2}=\frac{\sqrt{1+\frac{2\phi_2}{c^2}}}{\sqrt{1+\frac{2\phi_1}{c^2}}}\cdot\frac{\sqrt{1-\frac{V_2^2}{c^2}}(1-\frac{V_{1P}}{c})}{\sqrt{1-\frac{V_1^2}{c^2}}(1-\frac{V_{2P}}{c})} \tag{14}$$

In the heliocentric–celestial frame, the line-of-sight velocity of solar-surface particles is given by

$$\frac{V_{P1}}{c}=1-(1+z)\frac{\sqrt{1+\frac{2\phi_1}{c^2}}}{\sqrt{1+\frac{2\phi_2}{c^2}}}\cdot\frac{\sqrt{1-\frac{V_1^2}{c^2}}}{\sqrt{1-\frac{V_2^2}{c^2}}}\cdot(1-\frac{V_{P2}}{c}) \tag{12}$$

Since $\frac{\phi_1}{c^2}=\frac{1}{c^2}(-\frac{GM_s}{R_s})\approx-2.12\times10^{-6}$，$\frac{\phi_2}{c^2}=\frac{1}{c^2}(-\frac{GM_s}{r_2})$，$\frac{V_1^2}{c^2}:\ 10^{-8}$，$\frac{V_2^2}{c^2}:\ 10^{-6}$，$\frac{V_{P2}}{c}:\ 10^{-3}$，retaining only the leading-order terms yields the approximation

$$\begin{aligned}
\frac{V_{P1}}{c}&\approx1-(1+z)(1+\frac{\phi_1-\phi_2}{c^2})(1+\frac{V_2^2}{2c^2}-\frac{V_1^2}{2c^2})(1-\frac{V_{P2}}{c})\\
&\approx1-(1+\frac{\phi_1-\phi_2}{c^2}+\frac{V_2^2}{2c^2}-\frac{V_1^2}{2c^2})[1+z-(1+z)\frac{V_{P2}}{c}]\\
&\approx-z+(1+z)\frac{V_{P2}}{c}-(\frac{\phi_1-\phi_2}{c^2}+\frac{V_2^2}{2c^2}-\frac{V_1^2}{2c^2})[1+z-(1+z)\frac{V_{P2}}{c}]
\end{aligned}$$

$$\begin{aligned}
&\approx-z+(1+z)\frac{V_{P2}}{c}+\frac{\phi_2-\phi_1}{c^2}-\frac{V_2^2}{2c^2}+\frac{V_1^2}{2c^2}\\
&=z_g-z+(1+z)\frac{V_{P2}}{c}-\frac{V_2^2}{2c^2}+\frac{V_1^2}{2c^2}
\end{aligned} \tag{13}$$

This expression is accurate to order $10^{-8}$. Here the gravitational redshift term is $z_g=\frac{\phi_2-\phi_1}{c^2}$。For the CHASE mission (Li et al. 2022; Rao et al. 2024), the gravitational redshift takes a fixed value, $z_g=\frac{\phi_2-\phi_1}{c^2}=\frac{1}{c^2}(\frac{GM_s}{R_s}-\frac{GM_s}{r_2}):\ 10^{-6}$. For the near-Sun probe, the gravitational redshift parameter $z_g=\frac{1}{c^2}(\frac{GM_s}{R_s}-\frac{GM_s}{r_2})$ varies along the orbit.

Concerning the determination of particle temperature. Assuming the solar-surface particle temperature is isotropic, taking the perturbation term in (13) due to thermal motion, the thermal velocity satisfies,

$$\frac{V_{\mathrm{P}th}}{c} \approx \delta z(1-\frac{V_{\mathrm{P2}}}{c})+\frac{{V_{th}}^2}{2c^2} \tag{14}$$

where $\delta z$ is the spectral-line frequency-shift perturbation, and $V_{th}$ and $V_{\mathrm{P}th}$ are the thermal speed and its line-of-sight component, respectively. Furthermore,

$$\frac{V_{th}}{c} = \sqrt{3}\frac{V_{\mathrm{P}th}}{c} \tag{15}$$

Combining the above two relations yields

$$\frac{{V_{th}}^2}{c^2}-\frac{2}{\sqrt{3}}\frac{V_{th}}{c}+2\delta z(1-\frac{V_{\mathrm{P2}}}{c}) \approx 0 \tag{16}$$

from which the thermal speed is solved as

$$\frac{V_{th}}{c} \approx \frac{1}{\sqrt{3}}\left[1-\sqrt{1-6\delta z(1-\frac{V_{\mathrm{P2}}}{c})}\right] \tag{17}$$

To determine the bulk convection velocity of solar-surface material, we average (13) to obtain the line-of-sight convection velocity:

$$\frac{\left\langle V_{\mathrm{P1}}\right\rangle}{c} \approx z_g-\left\langle z\right\rangle+(1+\left\langle z\right\rangle)\frac{V_{\mathrm{P2}}}{c}-\frac{{V_2}^2}{2c^2}+\frac{\left\langle V_1^2\right\rangle}{2c^2}, \tag{18}$$

where $\left\langle V_1^2\right\rangle = {V_{conv}}^2+{V_{th}}^2$.

Because the gravitational field in the Sun's vicinity is weak and the velocities are low, the observed spectral wavelength shift is the sum of the gravitational redshift and the Doppler effect. From the measured value of $z$, one can therefore infer the chromospheric rotation velocity, the turbulent velocity of the surface material, and the particle thermal velocity and temperature.

## 4. **Microwave signal time delay for the near-Sun probe**

Previous investigations of the Shapiro effect have focused on planets at considerable distances from the Sun (Shapiro 1964; Bertotti et al. 2003). In contrast, manned spacecraft such as SCOPE (Lin et al. 2021, 2025) or PSP (Fox et al. 2016) can operate in close proximity to the Sun, enabling us to evaluate the Shapiro time delay under such extreme conditions. As shown in Fig. 2, we take the plane determined by the heliocenter, the ground receiving station, and SCOPE as the $xy$-coordinate plane, with the $x$-axis parallel to the line connecting SCOPE and the ground station (i.e., the microwave propagation path). For simplicity, the $x$-axis is not chosen along the Sun–Earth line. The SCOPE position coordinates are $(x_s, y_s)$, and the ground-station coordinates on Earth are $(x_e, y_e)$; additionally, $y_s = y_e = b$, which is the impact parameter of the microwave signal relative to the heliocenter.

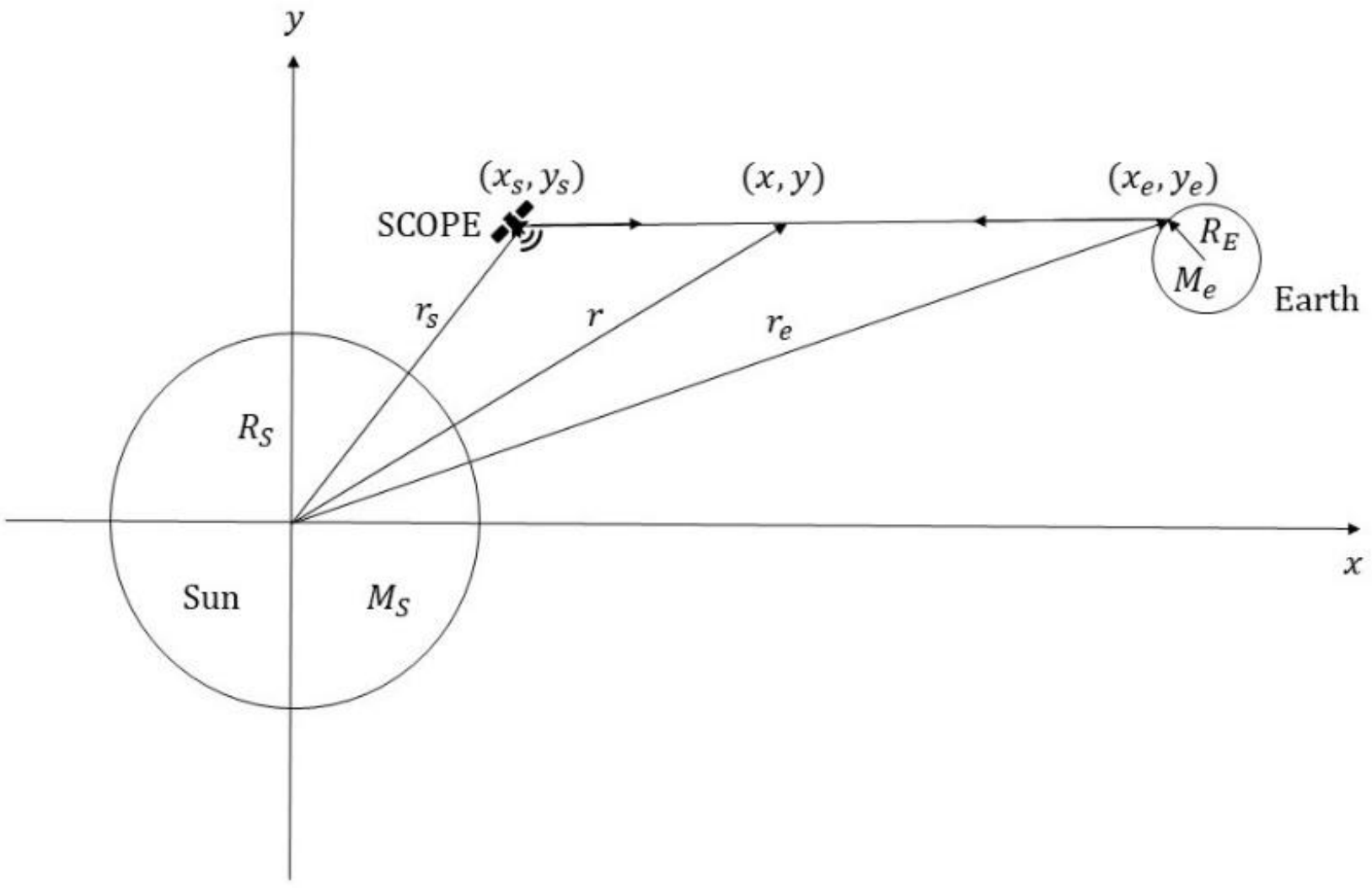

**Fig. 2** Schematic diagram of the signal delay for the near-Sun probe. The plane determined by the heliocenter, the ground receiving station, and SCOPE is taken as the $xy$-coordinate plane, with the $x$-axis parallel to the line connecting SCOPE and the ground station.

The gravitational potential is taken as $\phi = -\frac{GM_S}{r}$, and the gravitational potentials of the Earth and other planets are neglected. The spacetime line element in the Sun's weak field is

$$ds^2 = -\left(1+\frac{2\phi}{c^2}\right)c^2dt^2 + \left(1+\frac{2\phi}{c^2}\right)^{-1}(dx^2+dy^2+dz^2) \tag{19}$$

where the spatial coordinate distance is $dl = \sqrt{dx^2+dy^2+dz^2}$. For microwave signal propagation, $ds^2 = 0$, so the speed of the microwave signal is

$$\frac{dl}{dt} = c\left(1+\frac{2\phi}{c^2}\right) = c(1-\frac{2m_s}{r}) \tag{20}$$

with $m_s = \dfrac{GM_S}{c^2} \approx 1.477 \times 10^3 m$.

The coordinate time for a microwave signal to travel round-trip between the SCOPE location $(x_s, y_s)$ and the Earth's ground station $(x_e, y_e)$ is

$$\Delta t = \oint dt = 2\int_s^e \frac{1}{\dfrac{dl}{dt}} dl = 2\int_s^e \frac{dl}{c(1 - \dfrac{2m}{r})} \approx \frac{2}{c}\int (1 + \frac{2m_s}{r} + \frac{4{m_s}^2}{r^2}) dl \tag{21}$$

From Figure 2, $r = \sqrt{x^2 + {y_s}^2}$. Thus

$$\Delta t = \frac{2(x_e - x_s)}{c} + \frac{4m_s}{c}\int_{x_s}^{x_e} \frac{1}{\sqrt{x^2 + {y_s}^2}} dx + \frac{8{m_s}^2}{c}\int_{x_s}^{x_e} \frac{1}{x^2 + {y_s}^2} dx$$

$$= \frac{2(x_e - x_s)}{c} + \frac{4m_s}{c} \ln \frac{x_e + \sqrt{{x_e}^2 + {y_s}^2}}{x_s + \sqrt{{x_s}^2 + {y_s}^2}} + \frac{8{m_s}^2}{c|y_s|}\left( \arctan \frac{x_e}{|y_s|} - \arctan \frac{x_s}{|y_s|} \right) \tag{22}$$

The coordinate time for the signal to complete a round-trip between the SCOPE location and the ground observing point is therefore $2\Delta t$.

For a special case, such as the time delay of a planetary microwave reflection signal, the coordinate time delay becomes

$$\delta t = \frac{4m_s}{c} \ln \frac{(x_e + \sqrt{{x_e}^2 + {y_s}^2})\quad(x_s + \sqrt{{x_s}^2 + {y_s}^2})}{{y_s}^2} + \frac{8{m_s}^2}{c|y_s|}\left( \frac{\pi}{2} - \frac{|y_s|}{x_e} + \frac{\pi}{2} + \frac{|y_s|}{x_s} \right)$$

$$\approx \frac{4m_s}{c} \ln \left| \frac{x_e x_s}{{y_s}^2} \right| + \frac{8\pi {m_s}^2}{c|y_s|} \tag{23}$$

where we have used the approximation $\arctan u \approx \pm\dfrac{\pi}{2} - \dfrac{1}{u}$（provided that $u \to \pm\infty$）.

The last term is negligibly small, leading to the usual time-delay formula.

The proper time measured at the Earth's surface is

$$\Delta\tau = {\gamma_e}^{-1}\sqrt{-g_{00}(e)} \cdot 2\Delta t \tag{24}$$

where ${\gamma_e}^{-1} = \sqrt{1 - \dfrac{{v_E}^2}{c^2}}$, $\mathrm{v_E}$ is the Earth's orbital speed, $\mathrm{v_E} \approx 30 km/s$; and the metric time component at the Earth-surface observation point is $-g_{00}(e) = 1 - \dfrac{2GM_S}{c^2 r_e} - \dfrac{2GM_E}{c^2 R_E} = 1 - \dfrac{2m_s}{r_e} - \dfrac{2m_E}{R_E}$, with $m_E = \dfrac{GM_E}{c^2} \approx 4.436 \times 10^{-3} m$.

Hence

$$
\begin{aligned}
\Delta\tau &= \sqrt{1-\frac{{v_E}^2}{c^2}} \cdot \sqrt{1-\frac{2m_s}{r_e}-\frac{2m_E}{R_E}} \cdot \Delta t \\
&\approx (1-\frac{m_s}{r_e}-\frac{m_E}{R_E}-\frac{{v_E}^2}{2c^2}) \cdot \Delta t
\end{aligned}
\tag{25}
$$

If one assumes a Euclidean flat spacetime, the expected microwave propagation time is

$$
\Delta\tau_0 = \frac{2(x_e - x_s)}{c} \tag{26}
$$

Thus the time delay measured by the Earth observer is

$$
\begin{aligned}
\delta\tau &= \Delta\tau - \Delta\tau_0 = (1-\frac{m_s}{r_e}-\frac{m_E}{R_E}-\frac{{v_E}^2}{2c^2}) \cdot \Delta t - \frac{2(x_e - x_s)}{c} \\
&\approx -2(\frac{m_s}{r_e}+\frac{m_E}{R_E}+\frac{{v_E}^2}{2c^2}) \cdot \frac{x_e - x_s}{c} + \frac{4m_s}{c} \ln \frac{x_e + \sqrt{{x_e}^2 + {y_s}^2}}{x_s + \sqrt{{x_s}^2 + {y_s}^2}}
\end{aligned}
\tag{27}
$$

Consider a typical configuration: SCOPE at perihelion, with SCOPE and the Earth observer both in the ecliptic plane and on the same side of the Sun, i.e., $x_s = 5R_s$, $y_s = y_e = 0$, $x_e \approx 1AU$, $r_e = \sqrt{{x_e}^2 + {y_s}^2} \approx x_e = 1AU$. Then the time delay is

$$
\delta\tau \approx -2(\frac{m_s}{1AU}+\frac{m_E}{R_E}+\frac{{v_E}^2}{2c^2}) \cdot \frac{1AU - 5R_s}{c} + \frac{4m_s}{c} \ln \frac{1AU}{5R_s} \tag{28}
$$

Calculation yields that the first term in the above expression is $-15.7\mu s$, and the second term is ; therefore the total time delay is

$$
\delta\tau \approx -15.7\mu s + 75.0\mu s = 59.3\mu s \tag{29}
$$

Over this interval, the microwave propagation distance amounts to 18 km.

Consider another typical configuration: SCOPE at perihelion, with SCOPE and the Earth observer on opposite sides of the Sun, and the microwave signal just grazing the solar limb, i.e., $x_s = -5R_s$, $y_s = y_e = R_s$, $x_e = 1AU$, $r_e \approx x_e = 1AU \approx 215.0R_s$, The delay becomes

$$
\delta\tau \approx -2(\frac{m_s}{1AU}+\frac{m_E}{R_E}+\frac{{v_E}^2}{2c^2}) \cdot \frac{1AU + 5R_s}{c} + \frac{4m_s}{c} \ln \frac{215 + \sqrt{215^2 + 1}}{-5 + \sqrt{5^2 + 1}} \tag{30}
$$

Calculation gives the first term as $-16.4\mu s$, and the second as $165.1\mu s$, so the total time delay is

$$
\delta\tau \approx -16.4\mu s + 165.1\mu s = 148.7\mu s \tag{31}
$$

corresponding to a propagation distance of 44.6 km. Although the total time delay of SCOPE is a little smaller than those with planetary and deep space probes (Bertotti et al. 2003; Shapiro et al. 1968; Reasenberg et al. 1979; Durante et al. 2024), it is still a very valuable opportunity to test the Shapiro effect.

For the special case of PSP (Fox et al. 2016): PSP at perihelion, PSP and the Earth observer on opposite sides of the Sun, with the microwave signal just grazing the solar limb, i.e., $x_s = -10R_s$, $y_s = y_e = R_s$, $x_e = 1AU$, $r_e \approx x_e = 1AU \approx 215.0R_s$. The delay is then

$$\delta\tau \approx -2(\frac{m_s}{1AU} + \frac{m_E}{R_E} + \frac{{v_E}^2}{2c^2}) \cdot \frac{1AU + 10R_s}{c} + \frac{4m_s}{c} \ln \frac{215 + \sqrt{215^2 + 1}}{-10 + \sqrt{10^2 + 1}} \tag{32}$$

Calculation shows the first term to be $-16.77\mu s$, and the second $113.2\mu s$, yielding a total time delay of

$$\delta\tau \approx -16.8\mu s + 113.2\mu s = 96.4\mu s \tag{33}$$

## 5. Gyroscopic precession experiment

The major axis of the SCOPE elliptical orbit lies in the ecliptic plane. From the general-relativistic precession equation for a test-particle spin in the gravitational field of a central body,

$$\frac{d\mathbf{S}}{dt} = \mathbf{\Omega} \times \mathbf{S} \tag{34}$$

the precession angular velocity is

$$\mathbf{\Omega} = \frac{3GM_s}{2c^2r^3}(\mathbf{r} \times \mathbf{v}) + \frac{G}{c^2r^3}[\frac{3}{r^2}(\mathbf{J}_s \cdot \mathbf{r})\mathbf{r} - \mathbf{J}_s] \tag{35}$$

The Sun's angular momentum is $\mathbf{J}_s = J_s\hat{\mathbf{z}}$, directed along $\hat{\mathbf{z}}$; the gyroscope position vector relative to the Sun is $\mathbf{r} = r\hat{\mathbf{r}}$。

The two terms on the right-hand side correspond respectively to the geodetic precession and the frame-dragging precession.

The geodetic precession is:

$$\mathbf{\Omega}_{geo} = \frac{3GM_s}{2c^2r^3}(\mathbf{r} \times \mathbf{v}) = \frac{3m_s}{2r^3}h\hat{\mathbf{N}} \tag{36}$$

where $m_s = \frac{GM_s}{c^2}$， and $h$ is the specific angular momentum of the probe; the probe's angular momentum vector is along the orbital-plane normal $\hat{\mathbf{N}}$. Hence the geodetic precession angular speed scales inversely with the cube of the heliocentric distance and is proportional to the specific angular momentum $h$; its direction is along the orbital-plane normal $\hat{\mathbf{N}}$ making an angle with the ecliptic plane equal to the orbital inclination $i$.

The dragging (Lense–Thirring) precession is:

$$\mathbf{\Omega}_{dra} = \frac{G}{c^2 r^3}\left[\frac{3}{r^2}(\mathbf{J}_s \cdot \mathbf{r})\mathbf{r} - \mathbf{J}_s\right] = \frac{m_s}{r^3}\frac{J_s}{M_s}[3(\hat{\mathbf{z}} \cdot \hat{\mathbf{r}})\hat{\mathbf{r}} - \hat{\mathbf{z}}]. \tag{37}$$

where, $\frac{J_s}{M_s}$ is the Sun's specific angular momentum. This precession angular velocity also scales inversely with the cube of the heliocentric distance and is proportional to the Sun's specific angular momentum.

At perihelion, $r = r_{per} = 5R_s \approx 3.48 \times 10^9 m$,

$h = \sqrt{GMa(1-e^2)} = c\sqrt{m_s r_{per}(1+e)}$, where SCOPE's eccentricity is $e = 0.922$.The geodetic precession rate is then

$$\Omega_{geo,\max} = \frac{3m_s^{3/2}c}{2r_{per}^{5/2}}\sqrt{1+e} \approx 0.880'' / day \tag{38}$$

which is about 49 times the value measured by GP-B in Earth orbit (−6.6018 ± 0.0183 arcsec/yr) (Fukushima 1991).

At the SCOPE perihelion, $\hat{\mathbf{z}} \cdot \hat{\mathbf{r}} = 0$, so the dragging precession vector is

$$\mathbf{\Omega}_{dra} = \frac{m_s}{r_{per}^3}\frac{J_s}{M_s}(-\hat{\mathbf{z}}) \tag{39}$$

directed opposite to the solar rotation axis; its magnitude is

$$\Omega_{dra} = \frac{m_s}{r_{per}^3}\frac{J_s}{M_s} \tag{40}$$

The Sun's rotational angular momentum is difficult to measure and determine precisely. If we assume a uniform-density, spherically symmetric Sun, the solar angular momentum is expressed as $J_s = \frac{3}{5}M_s R_s^2 \omega_s$ ,however, this approximation overestimates the true value. Taking the solar rotation period as 24.47 days gives

$$\Omega_{dra} = \frac{3m_s}{5r_{per}^3}R_s^2\omega_s \approx 1.02 \times 10^{-8}\omega_s \approx 0.000540'' / day \tag{41}$$

Pijpers (1998), using helioseismological studies with SOHO and other space probes, has accurately inferred the internal rotation-angular-velocity distribution of the Sun; by combining this with a solar interior structure model (density as a function of radius), the total angular momentum is obtained through integration:

$J_s = (1.90 \pm 0.15) \times 10^{41} kg \cdot m^2 / \sec$。

Adopting the Pijpers (1998) value for the solar angular momentum, the SCOPE gyroscope dragging precession angle becomes

$$\Omega_{dra} = \frac{m_s}{r_{per}{}^3} \frac{J_s}{M_s} \approx 3.35 \times 10^{-15} / \sec \approx 0.0000597'' / day \tag{42}$$

The SCOPE gyroscope dragging precession rate is only about 0.0001 of its geodetic precession rate, i.e., four orders of magnitude smaller. This relatively small value arises because the dragging precession is proportional to the Sun's specific angular momentum, and the Sun rotates slowly with a small angular velocity.

The measured total precession angular velocity vector $\mathbf{\Omega}$ can be decomposed via the parallelogram rule along the $\hat{\mathbf{N}}$ and $\hat{\mathbf{z}}$ directions, yielding the geodetic component $\mathbf{\Omega}_{geo}$ and the dragging component $\mathbf{\Omega}_{dra}$. However, since the dragging contribution constitutes only about one ten-thousandth of the total, extracting its value from the measured geodetic precession is challenging.

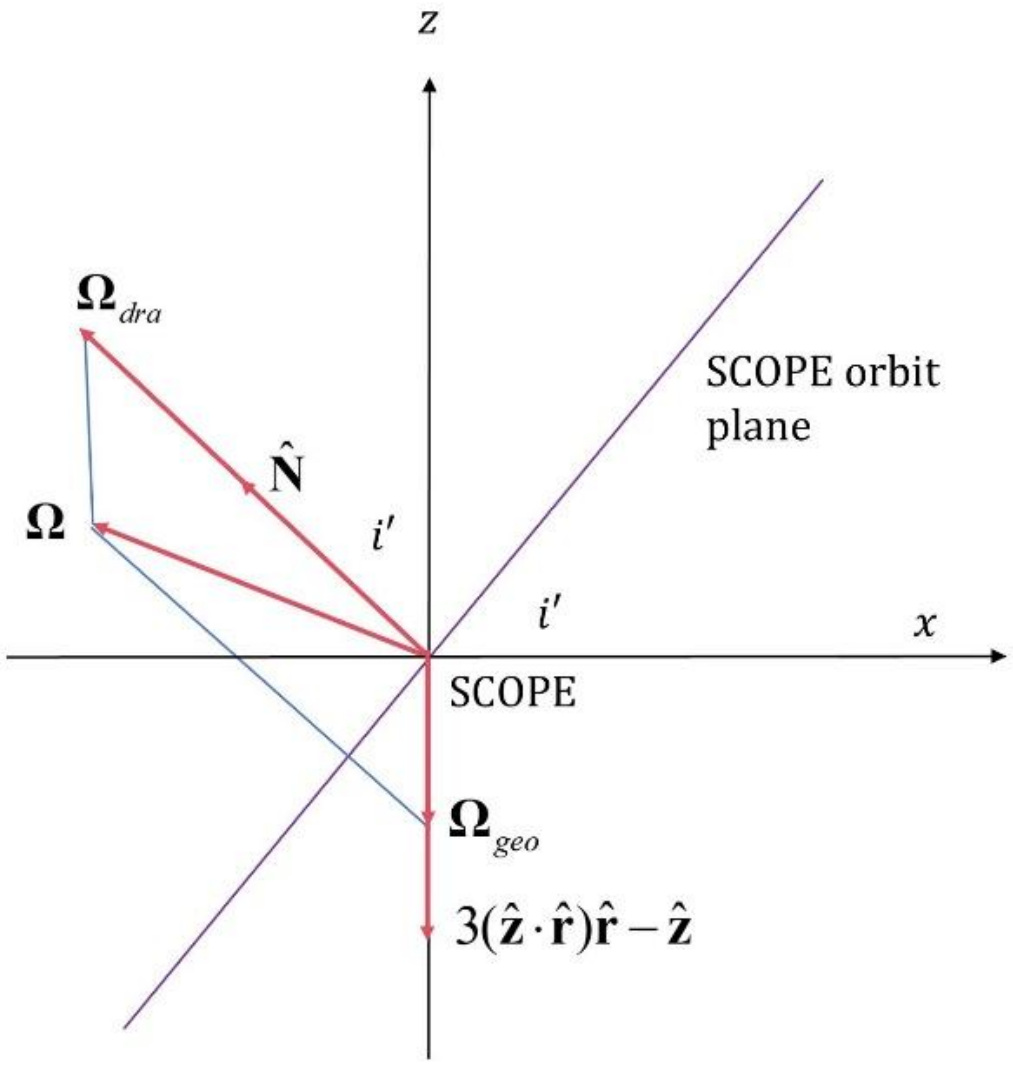

**Fig. 3** Schematic decomposition of the SCOPE gyroscope precession angular velocity. The z axis is along the solar rotation axis. $i'$ Is the angle between the $\hat{\mathbf{N}}$ normal of the SCOPE orbit plane and the solar rotation axis $\hat{\mathbf{z}}$, which is slightly deviated from the inclination $i$ (64.9°) of SCOPE.

NASA's Parker Solar Probe (PSP) (Fox et al. 2016; Raouafi et al. 2023), whose orbit

approximately lies in the ecliptic plane with an inclination ~3.4°, the geodetic and dragging precession rates are respectively: $\mathbf{\Omega}_{geo} = \frac{3m_s}{2r^3} c\sqrt{m_s r_{per}(1+e)}\hat{\mathbf{N}} = \frac{3m_s}{2r^3} c\sqrt{m_s r_{per}}\hat{\mathbf{N}}$ and $\mathbf{\Omega}_{dra} = \frac{m_s}{r^3}\frac{J_s}{M_s}(-\hat{\mathbf{z}})$ . The solar rotation axis $\hat{\mathbf{z}}$ is tilted by ~7.25° relative to the normal to the ecliptic plane. Hence, the angle between the solar rotation axis $\hat{\mathbf{z}}$ and the normal $\hat{\mathbf{N}}$ to the PSP orbital plane varies between approximately 3.9° and 10.7°, so the two directions are nearly parallel. Their ratio of the geodetic and dragging precession rates remains constant:

$$\frac{\Omega_{geo}}{\Omega_{dra}} = -\frac{c\sqrt{m_s r_{per}}}{\frac{J_s}{M_s}} = 1.006 \times 10^4 \tag{43}$$

Because the geodetic and dragging precession vectors are almost anti-parallel, it is very difficult to distinguish their relative contributions from the measured total precession rate alone.

At the PSP perihelion ($r = r_{per} = 10R_s \approx 6.96 \times 10^9 m$), the dragging precession rate is $\Omega_{dra} = -\frac{m_s}{{r_{per}}^3}\frac{J_s}{M_s} \approx -4.19 \times 10^{-16} / \text{sec} \approx 0.00000746'' / day$, and the geodetic precession rate is $\Omega_{geo} \approx 0.0750'' / day$.

## 6. Conclusions and discussion

This paper has presented a systematic analysis of the general-relativistic effects induced by the strong gravitational field and high-speed motion in the SCOPE mission (Lin et al. 2021, 2025), and has proposed corresponding measurement and correction strategies. The findings also include estimates for the PSP case.

**Gravitational redshift and Doppler effects in spectral measurements**: The extreme gravitational potential environment experienced by the SCOPE probe near perihelion renders the gravitational redshift significant. We have developed a complete spectral frequency-shift model that incorporates both the gravitational potential and the probe's velocity, enabling high-precision inversion of solar-surface bulk convection velocities, turbulent motions, and particle temperatures. This model provides the theoretical foundation for effectively isolating the gravitational redshift from the special-relativistic Doppler shift in the observed data.

**Shapiro time delay of microwave signals**: In the round-trip propagation of microwave signals between SCOPE and Earth, the Shapiro time delay caused by the solar gravitational field is remarkably prominent. Theoretical calculations show that for typical orbital configurations, this delay increases the signal travel time by utmost 149 microseconds, corresponding to an equivalent propagation distance of about 44.6 km. This magnitude far exceeds conventional measurement errors and therefore must be precisely corrected in orbit determination and precision ranging.

**Gyroscopic precession effects**: The SCOPE platform offers a unique opportunity to directly observe geodetic precession and the Lense–Thirring (frame-dragging) effect in the strong-field region near the Sun. The estimated geodetic precession reaches about 0.88 arcseconds per day, an effect that can be cumulatively measured by high-precision gyroscopes over the mission lifetime.

**Overall assessment**: The SCOPE mission will not only advance the frontiers of solar physics but will also function as a powerful "mobile relativity laboratory." Through careful analysis of its orbital dynamics and scientific payload data, the mission promises to deliver some of the most stringent tests to date of general relativity's central predictions—including gravitational redshift, time delay, and spin precession—under far more extreme conditions of gravitational field strength and velocity than previously accessible. These investigations are not only crucial for deepening our fundamental understanding of gravitational theory but also set new benchmarks for navigation, timing, and orbit prediction accuracy in future deep-space exploration endeavors.

## Acknowledgments

This work was supported by the National Natural Science Fundation of China (Grants No. 42130202, 12633011, 12627800), National Key R&D Program of China (Grant No. 2022YFF0503800), and the Shenzhen Technology Project (Grant No. JCYJ20241202123905008).